\documentclass[twocolumn,preprintnumbers,prl]{revtex4}
\usepackage{physics}
\usepackage{graphicx}
\usepackage{dcolumn}
\usepackage{bm}
\usepackage{color}
\usepackage{siunitx}
\usepackage{float}

\begin{document}

\title{Quantum teleportation between atomic and telecommunication wavelengths using whispering gallery mode resonators}

\author{Yen-Ju Chen$^{1,2,\dagger}$}
\email{yen-ju.chen@fau.de}

\author{Sheng-Hsuan Huang$^{1,2}$}
\thanks{These authors contributed equally to this work.}

\author{Thomas Dirmeier$^{1,2}$}
\author{Kaisa Laiho$^3$}
\author{Dmitry V. Strekalov$^2$}
\author{Andrea Aiello$^2$}
\author{Gerd Leuchs$^{1,2}$}
\author{Christoph Marquardt$^{1,2}$}

\affiliation{$^1$Department of Physics, Friedrich-Alexander-Universität Erlangen-Nürnberg, Staudtstrasse 7/A3, 91058 Erlangen, Germany.}
\affiliation{$^2$Max Planck Institute for the Science of Light, Staudtstrasse 2, 91058 Erlangen, Germany.}
\affiliation{$^3$German Aerospace Center (DLR e.V.), Institute of Quantum Technologies, Wilhelm-Runge-Str. 10, 89081 Ulm, Germany.}

\begin{abstract}


Quantum teleportation is a key building block for implementing hybrid quantum networks operating across multiple wavelength regimes. To efficiently interface atomic quantum memories with flying qubits transmitted through optical fiber channels, narrowband entangled photons with controllable bandwidths and tunable central wavelengths bridging atomic transitions and telecommunication wavelengths are highly desirable. 
Here, we demonstrate quantum teleportation between atomic and telecommunication wavelengths using independent narrowband photon sources based on whispering gallery mode resonators (WGMRs). 
The generated signal photons are tuned near the cesium D2 transition, while the idler photons lie in the telecom O-band. 
By leveraging the bandwidth tunability of WGMRs via evanescent coupling, we achieve spectral matching between independent narrowband sources and high-visibility Hong-Ou-Mandel interference. 
We experimentally realize quantum teleportation of photonic polarization states mediated by telecom photons, achieving teleportation fidelities exceeding the classical limit. 
Our results demonstrate the versatility of WGMR-based photon sources as a promising platform for hybrid quantum networks.

\end{abstract}

\maketitle




Quantum teleportation lies at the heart of advanced quantum technologies \cite{Bouwmeester97, Pfaff14, Sun16, Valivarthi16, Strobel25, Anderson20}, with applications ranging from quantum repeater \cite{Briegel98, Sangouard11, Azuma23}, measurement-based quantum computation \cite{Raussendorf01, Walther05, Pieter07} to quantum sensing \cite{Stas26, Padilla26PRA, Padilla26PRL}.
To realize scalable quantum communication networks, the integration of photonic qubits with long-lived quantum memories is essential for synchronizing inherent probabilistic photonic processes.
Atomic quantum memories are shown to be a promising candidate due to their long coherence times and their capability for high-fidelity storage and retrieval operations \cite{Choi08, Bao12}. 
However, photon wavelengths compatible with atomic transitions, such as those of cesium and rubidium, typically lie in the visible or near-infrared range, where optical fiber transmission suffers from significant loss. 
In contrast, low-loss transmission in optical fibers occurs in the telecommunication bands. This spectral mismatch between atomic quantum memories and optical fibers poses challenges for implementing long-distance quantum communication networks.

To build hybrid quantum networks operating at both atomic quantum memory wavelengths and telecommunication wavelengths, spontaneous parametric down-conversion (SPDC) provides a useful approach for generating highly-nondegenerate entangled photons \cite{Clausen11, Saglamyurek11, Lago-Rivera21}, in contrast to approaches relying on quantum frequency conversion \cite{Tanzilli05, Radnaev10, Bock18, Ikuta18, vanLeent22}.
Narrowband photon sources are particularly desirable for efficient interfacing with atomic quantum memories, whose typical linewidths are on the order of tens of megahertz or below.
To date, narrowband SPDC sources have been demonstrated in various cavity configurations \cite{Chuu12,Moqanaki19,Fekete13,Kuklewicz06,Förtsch13}. 
In particular, whispering gallery mode resonators (WGMRs) based on nonlinear material have emerged as a powerful tool for realizing highly efficient narrowband photon source due to their high quality factor and small mode volume \cite{Förtsch13,Schunk15, Huang24, Huang25, Chen26, Huang26}.
By exploiting total internal reflection within the WGMR, triple-resonance conditions can be naturally satisfied over a broad spectral range without the need for optical coatings.
Moreover, WGMRs enable widely and continuously tunable photon bandwidths through precise control of the evanescent coupling strength between the resonator and the coupler. 
Such bandwidth tunability is generally challenging to achieve in conventional high-Q resonators, which may require the introduction of controllable intracavity losses.
These features make WGMR a highly versatile photon source, capable of interfacing with other narrowband photon sources as well as a wide range of atomic systems, without the need for additional frequency filtering or conversion.

In this work, we demonstrate quantum teleportation between atomic and telecommunication wavelengths using independent narrowband photon sources based on WGMRs. 
The generated signal photons are tuned to match the cesium D2 transition, while the idler photons lie in the telecommunication O-band. 
By employing two independent WGMR-based photon sources and performing Bell-state measurements on the telecom photons, we realize quantum teleportation of polarization states across spectrally distinct regimes. 
Our work paves the way toward hybrid quantum networks that interface atomic quantum memories with long-distance fiber-based quantum communication infrastructure.


\begin{figure*}[ht]
\centering
\includegraphics[width=17.5cm]{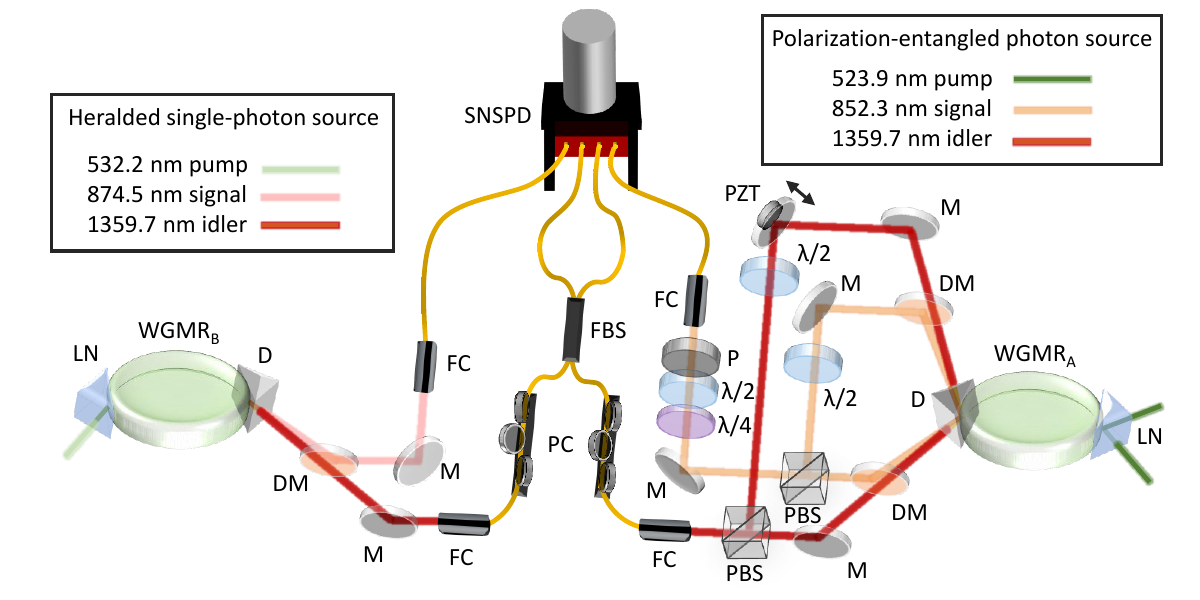}
\caption{\label{fig:exp setup}
Schematic of the experimental setup.
LN, x-cut lithium niobate prism; WGMR, whispering gallery mode resonator; D, diamond prism; DM, dichroic mirror; M: mirror; FC, fiber collimator; PC, polarization controller; PBS, polarizing beam splitter; PZT, piezo-electric transducer; FBS, fiber-based beam splitter; $\lambda/4$, quarter-wave plate; $\lambda/2$, half-wave plate; P, linear polarizer; SNSPD, superconducting nanowire single-photon detector.
}
\end{figure*}

The experimental setup is shown in Fig.~\ref{fig:exp setup}. 
To prepare nondegenerate polarization-entangled photons compatible with both atomic quantum memories and telecommunication applications, the first WGMR is pumped with a 523.9 nm laser, generating signal photons at 852.3 nm and idler photons at 1359.7 nm under type-I phase-matching condition.
The signal wavelength is set close to the cesium D2 transition, while the idler wavelength is engineered to lie within the telecommunication O-band.
The polarization-entangled photons are prepared by pumping the WGMR in both the clockwise (CW) and counterclockwise (CCW) directions via a x-cut lithium niobate (LN) prism, while a diamond prism is used to coupled out the generated photons \cite{Huang24}. 
The polarization of the photons generated in the CW mode is first orthogonally rotated by 90 degrees using half-wave plates (HWPs). The signal photons from the CW mode are then recombined with those from the CCW mode at a polarizing beam splitter (PBS). In parallel, the idler photons from the CW mode are overlapped with those from the CCW mode at a second PBS. 
By coherently superposing both signal and idler modes, we generate the polarization-entangled state: $\ket{\phi} =  (\ket{HH} + e^{i\phi}\ket{VV})/\sqrt{2}$. 
The relative phase $\phi$ between the $\ket{HH}$ and $\ket{VV}$ components is precisely controlled via an adjustable optical path displacement introduced by a mirror mounted on a piezoelectric transducer (PZT). 
The polarization-entangled photons are characterized prior to the quantum teleportation experiment by performing the quantum state tomography \cite{James01}. Analysis of the reconstructed density matrix reveals high-quality entanglement, with a Wootters concurrence of $0.953\pm0.002$ \cite{Wootters98}. 
To coarsely tune the central wavelength of heralded single-photons close to that of polarization-entangled photons, the second WGMR is pumped with a 532.2 nm laser to generate signal and idler photons at wavelengths of 874.5 nm and 1359.7 nm, respectively.
The nondegenerate photon pairs are spatially separated by a dichroic mirror (DM) and coupled into two single-mode fibers. The signal photons are sent to a superconducting nanowire single-photon detector (SNSPD) for heralding, while the idler photons are delivered to a fiber-based beam splitter (FBS) for Bell-state measurement (BSM).
The antisymmetric Bell state $\ket{\Psi^{-}}=(\ket{HV}-\ket{VH})/\sqrt{2}$ can be identified when the two idler photons exit the FBS through different output ports.
Upon successful BSM, the quantum state of the teleported photons can be characterized by analyzing the four-fold coincidence counts in different polarization projection bases.
To maximize the success probability of Bell-state projection, the photons from two independent photon sources arriving at the BSM setup must be rendered indistinguishable \cite{Töppel12}.
In addition to polarization, spatial, and temporal mode matching, achieving spectral indistinguishability is particularly challenging for interference between independent narrowband photon sources due to their extremely narrow bandwidths. 

\begin{figure}[!t]
\centering
\includegraphics[width=8.5cm]{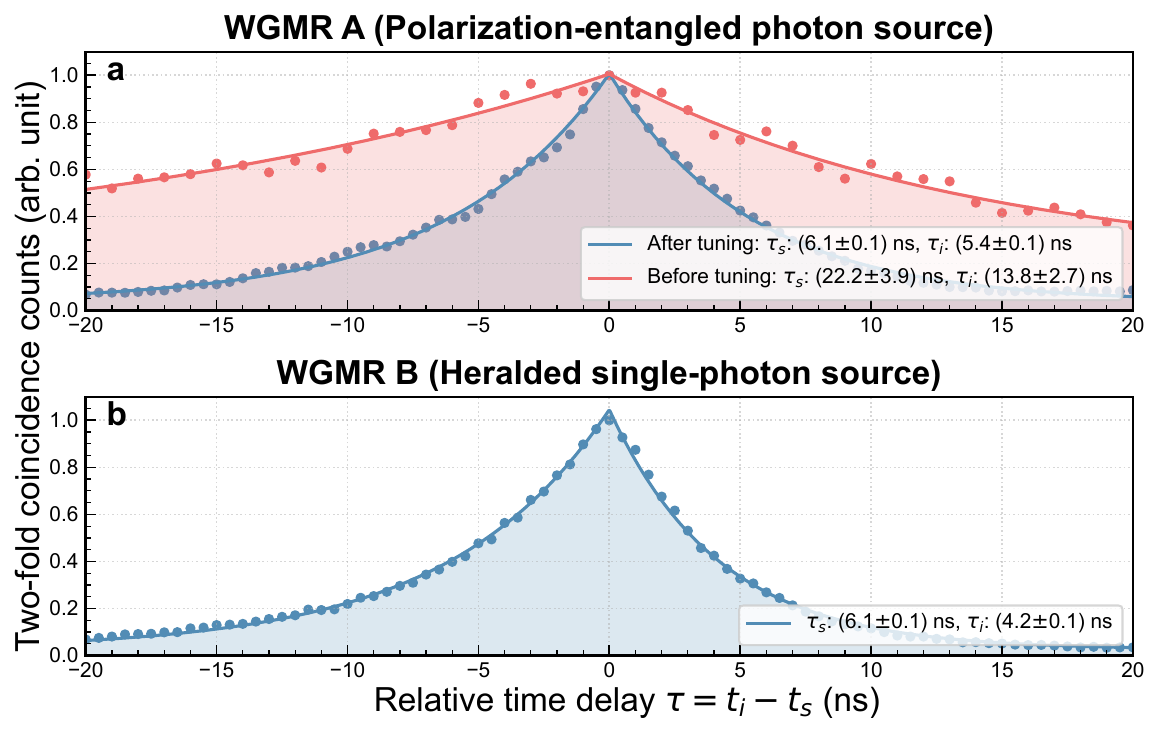}
\caption{Temporal wave packet of photon pairs from \textbf{a} polarization entangled photon source and \textbf{b} heralded single-photon source. 
Before bandwidth tuning, the signal and idler bandwidths of the polarization-entangled photons (shown in red in \textbf{a}) are $(7.2\pm1.3)$ MHz and $(11.5\pm2.3)$ MHz, respectively. After tuning, the idler photon bandwidth (shown in blue in \textbf{a}) is $(29.5\pm0.5)$ MHz.
These cavity decay rates are obtained by fitting the measured wave packets with double-sided exponential decay functions.
The cavity decay rate of the signal and idler photons from the heralded single-photon source, shown in blue in \textbf{b}, are $\tau_s=(6.1\pm0.1)$ ns and $\tau_i=(4.2\pm0.1)$ ns, corresponding to photon bandwidths of $(26.1\pm0.4)$ MHz and $(37.9\pm0.9)$ MHz, respectively. 
}
\label{fig:tunableBW}
\end{figure}

The central frequencies of the photons are determined by pumping the WGMRs above the optical parametric oscillator (OPO) threshold and measuring the frequencies of down-converted light with a high precision wavelength meter. 
The WGMR temperature is first fine-tuned to lock the cavity resonant to the laser frequency based on the Pound-Drever-Hall (PDH) technique \cite{Shafiee20}.
Then, the idler frequencies are matched by fine-tuning the pump laser frequencies. 
To further optimize the central frequency indistinguishability, mechanical strain is applied to the WGMRs while monitoring the second-order correlation function at the two outputs of the FBS \cite{Pollinger09}. 
When the idler photons from two sources are nondegenerate, the correlation function exhibits a sinusoidal modulation whose oscillation period scales with the frequency difference between the photons \cite{Huang26arXiv}. 
By strain-tuning the WGMRs, we suppress the beating signal in the correlation function, thus achieving the optimal central frequency indistinguishability.
In addition to central frequency indistinguishability, photon bandwidths matching is crucial for enhancing the success probability of BSM. 
The photon bandwidths can be widely and continuously tuned by controlling the coupling strength between each WGMR and its corresponding prism couplers \cite{Förtsch13}.
The measured temporal wave packets of the photon pairs are shown in Fig.~\ref{fig:tunableBW}. 
Before bandwidth tuning, the idler photons from the polarization-entangled photon source exhibits a bandwidth of $(11.5\pm2.3)$ MHz, which is incompatible with that of the heralded single-photon source, measured at $(37.9\pm0.9)$ MHz. 
By adjusting the position of the diamond prism coupler, the idler bandwidth is tuned to $(29.5\pm0.5)$ MHz, achieving improved spectral matching between the two sources.


\begin{figure}[!t]
\centering
\includegraphics[width=8.5cm]{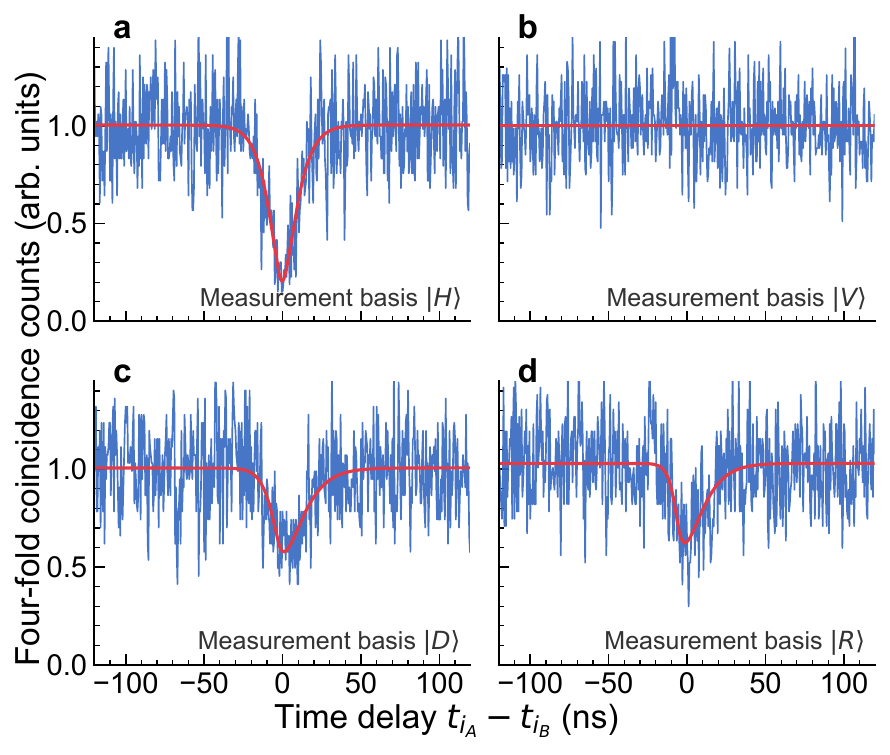}
\caption{Four-fold coincidence counts (arbitrary units) for the input state $\ket{H}$ measured in the \textbf{a} $\ket{H}$, \textbf{b} $\ket{V}$, \textbf{c} $\ket{D}=(\ket{H} + \ket{V})/\sqrt{2}$ and \textbf{d} $\ket{R}=(\ket{H} - i\ket{V})/\sqrt{2}$ polarization bases. The red lines are the theoretical fit.}
\label{fig:HOM}
\end{figure}

After optimizing the photon indistinguishability, we proceed to demonstrate quantum teleportation.
Since the SPDC sources are driven by continuous-wave lasers, the arrival time difference between the idler photons from the two sources at the FBS cannot be deterministically controlled. 
The four-fold coincidence count is post-selectively analyzed by first extracting the time tags where the two signal detectors click within a time window $\Delta t$ of $\pm150$ ns, then correlating the idler detection events within the coherence time of the corresponding photon pairs. 
The time window $\Delta t$ is chosen to be longer than the coherence time of the photon pairs, while the coincidence window for the photon pairs ranges from $-2\tau_s$ to $2\tau_i$  \cite{Huang25}.
The measured four-fold coincidence counts for the teleportation of input state $\ket{H}$ under various measurement bases are shown in Fig.~\ref{fig:HOM}.
When the idler joint state is projected onto the $\ket{\Psi^{-}}$ Bell-state, the polarization of the teleported signal photons is then projected onto $\ket{V}$ before the application of any unitary transformation. Consequently, no four-fold coincidence counts are expected when the teleported signal photon is measured in the $\ket{H}$ basis. This state projection leads to a Hong-Ou-Mandel (HOM) dip as shown in Fig.~\ref{fig:HOM}a. 
Due to the long temporal wave packet of the photon pairs, the HOM dip can be directly resolved in the time domain by using SNSPDs and high-precision time tagger.
The measured visibility of the HOM dip is $(82.8\pm 8.7)\%$, in good agreement with the theoretical expectation based on a peak value of the input signal-idler cross-correlation function $g_{si}^{(2)}(0)\approx80$ measured in the experiment \cite{Huang25}. 
In contrast, when the signal photons are measured in the $\ket{V}$ basis, the coincidence counts within the HOM dip increase, resulting in a nearly flat curve (Fig.~\ref{fig:HOM}b).

\begin{figure}[!t]
\centering
\includegraphics[width=8.5cm]{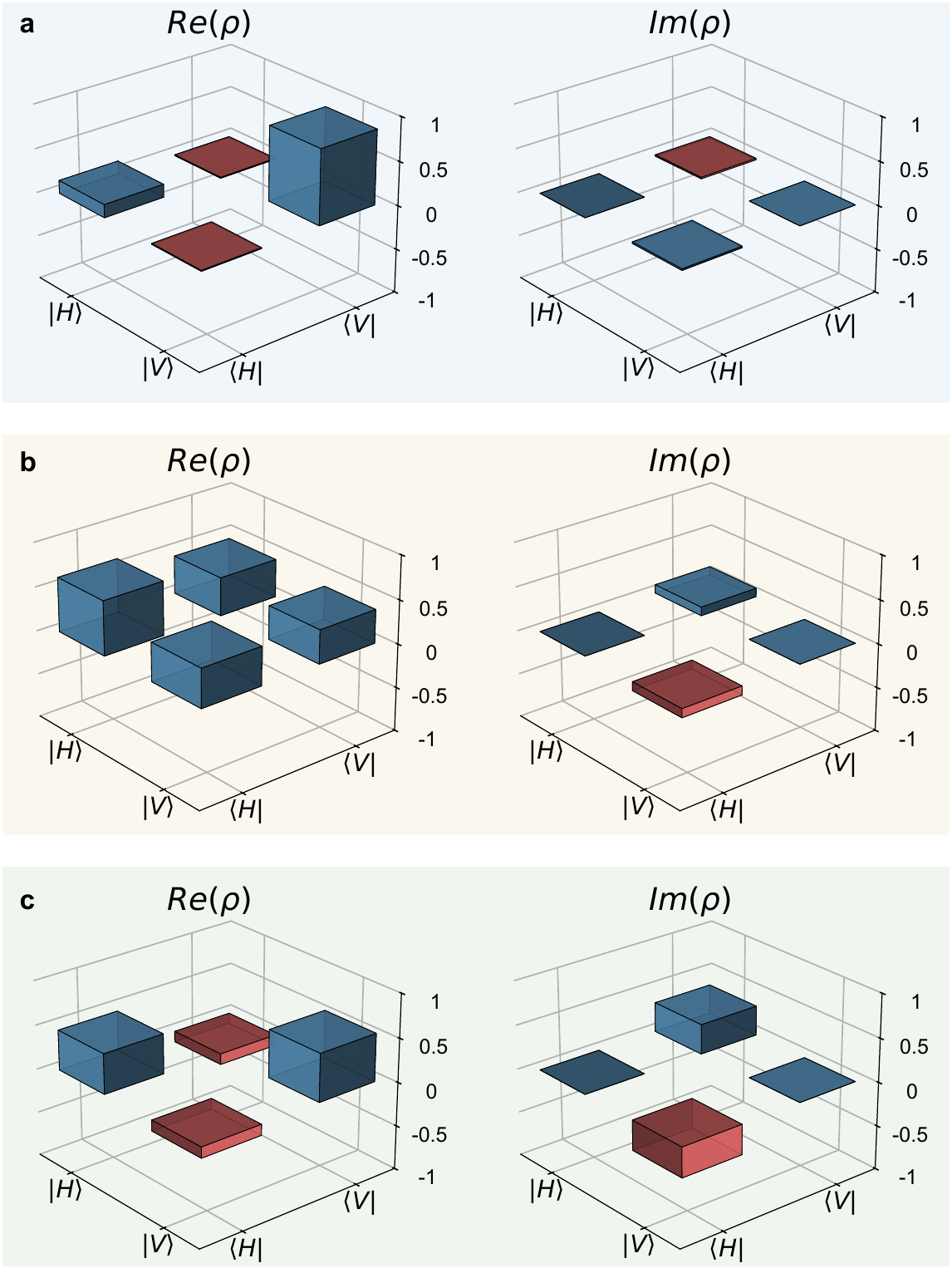}
\caption{Reconstructed density matrix of the teleported state prior to the application of any unitary transformation. The input states are \textbf{a} $\ket{H}$, \textbf{b} $\ket{D}=(\ket{H} + \ket{V})/\sqrt{2}$, and \textbf{c} $\ket{R}=(\ket{H} - i\ket{V})/\sqrt{2}$, respectively.}
\label{fig:den mat}
\end{figure}

To further characterize the teleported state, the four-fold coincidence counts of the signal photon measured in the diagonal $\ket{D} = (\ket{H} + \ket{V})/\sqrt{2}$ and right-circular $\ket{R} = (\ket{H} - i\ket{V})/\sqrt{2}$ bases are shown in Fig.~\ref{fig:HOM}c and Fig.~\ref{fig:HOM}d, respectively. In these bases, the coincidence counts are expected to decrease to half of those measured in the $\ket{V}$ basis. The measured HOM dip visibilities for the $\ket{D}$ and $\ket{R}$ bases are $(42.6\pm 15.3)\%$ and $(39.4\pm 14.8)\%$, respectively.
Fig.\ref{fig:den mat}a shows the reconstructed density matrix of the teleported state for the input state $\ket{H}$, prior to the application of any unitary transformation.
The teleportation fidelity with respect to the target state $\ket{\psi}$, defined as $F=\bra{\psi}\rho\ket{\psi}$, is analyzed to be $0.84\pm0.08$, which exceeds the classical bound of 2/3 \cite{Massar95}. 
The uncertainty of the teleportation fidelity is obtained from Monte-Carlo simulations assuming Poissonian statistics for the measured four-fold coincidence counts.
We note that these relatively large uncertainties are mainly due to the low four-fold coincidence count rate and can be reduced by extending the measurement time.
To further characterize the quantum state transfer, we perform the teleportation protocol with other mutually unbiased polarization states. 
Fig.~\ref{fig:den mat}b and Fig.~\ref{fig:den mat}c show the reconstructed density matrices for the input state $\ket{D}=(\ket{H}+\ket{V})/\sqrt{2}$ and $\ket{R}=(\ket{H}+i\ket{V})/\sqrt{2}$, respectively.
The corresponding fidelities are $0.84\pm0.15$ and $0.82\pm0.10$. 
These results demonstrate the high performance of quantum
teleportation enabled by WGMR-based narrowband photon sources. 

\section{Conclusion}\label{sec Conslusion}

In this work, we demonstrated quantum teleportation using independent narrowband photon sources based on WGMRs.
By exploiting the spectral tunability of WGMR-based photon sources, narrowband photons from two independent sources are made indistinguishable and successfully interfere, achieving a HOM visibility of $(82.8\pm 8.7)\%$. 
The resulting teleportation fidelities all exceed 0.8, surpassing the classical limit.
Leveraging total internal reflection of light within the WGMR, highly-nondegenerate photon pairs spanning atomic and telecom wavelengths can be directly generated without additional quantum frequency conversion. Notably, compared with quantum teleportation using degenerate photon pairs at atomic wavelengths, our approach allows the transmission distance to be greatly extended while maintaining teleportation fidelities above the classical limit (see supplementary information for more details).
In our experiment, the teleportation fidelity is mainly limited by the HOM interference visibility and can be further improved by raising the cross-correlation value of the input photon pairs.
We note that by tuning the pump wavelength of the heralded single-photon source, the signal wavelength can be shifted to the cesium D1 transition (894 nm) while maintaining the idler wavelength at 1360 nm for quantum telecommunications. 
This spectral flexibility provides a pathway for quantum state transfer or entanglement swapping across different atomic transitions. Our results demonstrate WGMR-based narrowband photon source as a promising platform for realizing hybrid quantum networks.

\section{Acknowledgment}

This research was conducted within the scope of the project QuNET, funded by the German Federal Ministry of Research, Technology, and Space (BMFTR) in the context of the federal government’s research framework in IT-security ``Digital. Secure. Sovereign'' (Project No. 16KIS1264 and No. 16KIS1764), and by European Union’s Horizon Europe research and innovation programme under the project “Quantum Secure Networks Partnership" (QSNP, grant agreement No 101114043).

\bibliography{sn-bibliography}

\end{document}


\date{}
\maketitle

\section{Density matrices of the polarization-entangled state}

The polarization-entangled state is characterized by using standard quantum state tomography. In short, the quantum state is measured in the 16 bases given in \cite{James01}. Based on the measured coincidence counts, the density matrices of the state can then be reconstructed by linear matrix inversions. 
Due to statistical fluctuations of coincidence counts, the reconstructed density matrix may violate basic properties of a physical quantum state, such as Hermiticity and positivity. To address this problem, following the maximum likelihood estimation approach described in \cite{James01}, a likelihood function is introduced to estimate the density matrices based on a standard numerical optimization algorithm. In this work, the optimization is implemented by using the L-BFGS-B algorithm.
To estimate the uncertainties of the density matrices, we apply Monte-Carlo simulations assuming Poissonian distributions for the measured coincidence counts. Applying the aforementioned analysis, the real part of the reconstructed density matrix is
\[
\begin{bmatrix}
0.485\pm0.002 & 0.041\pm0.002 & 0.059\pm0.002 & -0.472\pm0.001 \\
0.041\pm0.002 & (9.6\pm0.4)\times10^{-3} & (5.8\pm0.4)\times10^{-3} & -0.033\pm0.002 \\
0.059\pm0.002 & (5.8\pm0.4)\times10^{-3} & (8.7\pm0.4)\times10^{-3} & -0.057\pm0.002 \\
-0.472\pm0.001 & -0.033\pm0.002 & -0.057\pm0.002 & 0.497\pm0.002
\end{bmatrix}.
\]

The imaginary part of the density matrix is
\[
\begin{bmatrix}
0.000 & 0.043\pm0.002 & (-0.8\pm1.9)\times10^{-3} & -0.016\pm0.005 \\
-0.043\pm0.002 & 0.000 & (-6.9\pm0.3)\times10^{-3} & 0.045\pm0.002 \\
(0.8\pm1.9)\times10^{-3} & (6.9\pm0.3)\times10^{-3} & 0.000 & 0.006\pm0.002 \\
0.016\pm0.005 & -0.045\pm0.002 & -0.006\pm0.002 & 0.000
\end{bmatrix}.
\]

Based on the reconstructed density matrices $\hat{\rho}$, the analyzed purity $P=\Tr(\hat{\rho}^2)$ and the fidelity $F=\bra{\Phi^-}\hat{\rho}\ket{\Phi^-}$ with respect to the Bell state $\ket{\Phi^{-}} = (\ket{HH} - \ket{VV})/\sqrt{2}$ are $0.956\pm0.002$ and $0.963\pm 0.001$, respectively.

\section{Density matrices of the teleported states}

The teleported states are analyzed by using standard single-qubit state tomography \cite{Altepeter}. The uncertainties of the density matrices are estimated by applying Monte-Carlo simulations assuming Poissonian statistics for the measured coincidence counts. Note that the teleported states are analyzed prior to the application of unitary transformation to reconstruct the input state. For the teleportation of an input state $\ket{H}$, the teleported state is
\[
\begin{bmatrix}
0.156\pm0.077 & (0.002\pm0.180)+i(0.031\pm0.176) \\
(0.002\pm0.180)-i(0.031\pm0.176) & 0.841\pm0.077 
\end{bmatrix}.
\]
The analyzed purity and the teleportation fidelity are $0.87\pm0.12$ and $0.84\pm0.08$, respectively. 
We note that these relatively large uncertainties are mainly due to the low four-fold coincidence count rate and can be reduced by extending the measurement time.
For an input state $\ket{D}$, the teleported state is
\[
\begin{bmatrix}
0.606\pm0.095 & (0.340\pm0.149)-i(0.079\pm0.153) \\
(0.340\pm0.149)+i(0.079\pm0.153) & 0.394\pm0.095 
\end{bmatrix}.
\]
The analyzed purity and the teleportation fidelity are $0.88\pm0.15$ and $0.84\pm0.15$, respectively. 
For an input state $\ket{R}$, the teleported state is
\[
\begin{bmatrix}
0.456\pm0.114 & (-0.094\pm0.178)-i(0.324\pm0.096) \\
(-0.094\pm0.178)+i(0.324\pm0.096) & 0.544\pm0.114 
\end{bmatrix}.
\]
The analyzed purity and the teleportation fidelity are $0.84\pm0.13$ and $0.82\pm0.10$, respectively.

\section{The teleportation protocol}

Here, we describe the teleportation protocol used in the paper. In the experiment, the polarization-entangled state we prepared with the first whispering gallery mode resonator (\(\mathrm{WGMR_A}\)) is \(\ket{\Phi^{-}}_\mathrm{A} =  \frac{1}{\sqrt{2}}(\ket{HH} - \ket{VV})_\mathrm{A}\). The input state prepared with the \(\mathrm{WGMR_B}\) is \(\ket{\psi}_\mathrm{B} = (\alpha\ket{H} + \beta\ket{V})_\mathrm{B}\), where \(\alpha\) and \(\beta\) are complex variables satisfying the condition \(|\alpha|^2 + |\beta|^2 = 1\). The three-qubit state can be expressed as

\begin{equation}
    \label{eq:triqubit}
    \begin{split}
        \ket{\Phi^-}_\mathrm{A} \otimes \ket{\psi}_\mathrm{B} = 
        & \frac{1}{2} \biggl[ (\alpha\ket{H}-\beta\ket{V})_\mathrm{A}\otimes\ket{\Phi^+}_\mathrm{AB} + (\alpha\ket{H}+\beta\ket{V})_\mathrm{A}\otimes\ket{\Phi^-}_\mathrm{AB} \\
        & + (\beta\ket{H}-\alpha\ket{V})_\mathrm{A}\otimes\ket{\Psi^+}_\mathrm{AB} + (\beta\ket{H}+\alpha\ket{V})_\mathrm{A}\otimes\ket{\Psi^-}_\mathrm{AB} 
        \biggr],
    \end{split}
\end{equation}
where \(\ket{\Phi^{\pm}}\) and \(\ket{\Psi^{\pm}}\) are the four Bell states, and the subscript "AB" denotes the two-qubit state with one photon from the \(\mathrm{WGMR_A}\) and the other from the \(\mathrm{WGMR_B}\).

To extract the teleported state, the two-qubit state first undergoes a Bell state measurement~(BSM). When the two photons are separately guided into the two input ports of a 50/50 beam splitter, due to the the Hong-Ou-Mandel (HOM) effect, the two photons will leave the beam splitter from the two output ports. Whereas for the other three cases, both photons will leave together from the same output port. Therefore, when a coincidence is found between the two output ports, the three-qubit state is projected onto
\begin{equation}
    \label{eq:stateproject}
    \begin{split}
        \ket{\Phi^-}_\mathrm{A} \otimes \ket{\psi}_\mathrm{B} \Rightarrow \frac{1}{2} (\beta\ket{H}+\alpha\ket{V})_\mathrm{A}\otimes\ket{\Psi^-}_\mathrm{AB}.
    \end{split}
\end{equation}

Based on Eq.\eqref{eq:stateproject}, we know that when the input states are prepared in H, D, R states, the teleported states become
\begin{equation}
    \label{eq:stateteleported}
    \begin{split}
        \ket{H} \Rightarrow \ket{V}, \\
        \ket{D} \Rightarrow \ket{D}, \\
        \ket{R} \Rightarrow \ket{L}.
    \end{split}
\end{equation}

\section{Analysis of transmission distance for quantum teleportation}

\begin{figure}[!t]
\centering
\includegraphics[width=8.5cm]{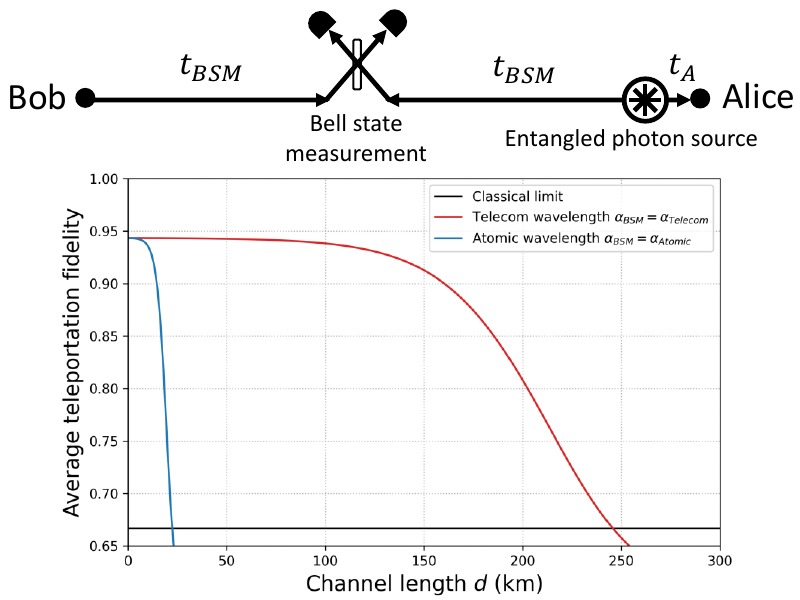}
\caption{Average teleportation fidelity as a function of channel length at different operation wavelength. In the calculations, we choose $\alpha_{Atomic}=3.5$ dB/km, $\alpha_{Telecom}=0.18$ dB/km, $\eta_{Atomic}=\eta_{Telecom}=0.8$, $V_{HOM}=0.83$, $D_{Atomic}=5$ Hz, $D_{Telecom}=100$ Hz. Here, we consider a coincidence window of 300 ns.}
\label{fig:fid_vs_wl}
\end{figure}

In this section, we analyze the average teleportation fidelity as a function of channel length. 
As shown in Fig. \ref{fig:fid_vs_wl}, we consider a quantum relay scheme where Alice prepare an entangled-photon pair, sending one photon to a quantum relay located midway along the quantum channel for a BSM, while storing the other photon locally for a subsequent measurement. Meanwhile, Bob prepares a single photon and sends it to the quantum relay for the BSM.
Conditioned on a measurement in the correct basis, the probability that Alice successfully detects a noiseless signal is given by \cite{Collins05}

\begin{equation}
    \label{eq:P_A}
        P_{A_{signal}} = t_A\eta_A(1-D_A),
\end{equation}

\noindent where $t=10^{-\alpha d/10}$ is the transmission of photon passing though $d$ km of quantum channel with a propagation loss of $\alpha$ dB/km. $\eta$ is the quantum efficiency of the detector. $D$ is the dark count probability of the detector.

Similarly, the detection probability of a successful BSM is given by

\begin{equation}
    \label{eq:P_BSM}
        P_{BSM_{signal}} = \frac{1}{2}[t_{BSM}\eta_{BSM}(1-D_{BSM})]^2,
\end{equation}

Here, we consider a BSM based on linear optics that can distinguish two Bell states \cite{Yin12}. The overall probability of a success quantum teleportation is 

\begin{equation}
    \label{eq:P_succ}
        P_{signal} = P_{A_{signal}}P_{BSM_{signal}}V_{opt},
\end{equation}

\noindent where $V_{opt}$ denotes the probability when the optical system perfectly works. Without loss of generality, we assume $t_A=1$ and $V_{opt}=1$. 

We next calculate the total probability of receiving coincidence detection events, which includes both real signals and noise. The probability for receiving a detection click in the measurement system $i$ is  

\begin{equation}
    \label{eq:P_i}
        P_{i} = [t_{i}\eta_{i}+2(1-t_{i}\eta_{i})D_i](1-D_{i}).
\end{equation}

The total probability can then be written as

\begin{equation}
    \label{eq:P_tot}
        P_{total} = P_{A}[P_{BSM}^2-\frac{1}{2}(1-2D_{BSM})(t_{BSM}\eta_{BSM})^2(1-D_{BSM})^2].
\end{equation}

The average teleportation fidelity is given by \cite{deRiedmattem04}

\begin{equation}
\begin{aligned}
    \label{eq:Fid}
    F&=\frac{1}{3}F_{equator}+\frac{2}{3}F_{poles} \\
    &=\frac{1}{3}(\frac{1+V_{HOM}}{2})+\frac{2}{3}(\frac{P_{signal}}{P_{total}}),
\end{aligned}
\end{equation}

\noindent where $V_{HOM}$ is the HOM interference visibility. 
Fig. \ref{fig:fid_vs_wl} shows the average teleportation fidelity as a function of channel length at different operation wavelength using the HOM visibility from our experiment. 
We consider photons transmitted through optical fibers to the relay for the BSM. When degenerate photon pairs at atomic wavelength are used, the transmission distance is limited to less than 25 km to maintain an average teleportation fidelity above the classical limit of 2/3. 
In contrast, using nondegenerate photon pairs at telecom O-band allows an extended transmission distance of over 200 km.